\documentclass[letterpaper]{article}
\usepackage{aaai2027}
\usepackage[hyphens]{url}
\usepackage{graphicx}
\usepackage{natbib}
\usepackage{caption}
\usepackage{booktabs}
\usepackage{multirow}
\usepackage{array}
\usepackage{amsmath}
\usepackage{amssymb}
\usepackage{xcolor}

\copyrighttext{Preprint. The copyrighted version of this paper will appear in the Proceedings of the AAAI Conference on Artificial Intelligence (AAAI-27), published by the Association for the Advancement of Artificial Intelligence (www.aaai.org).}

\title{What Are We Measuring? Trivial Baselines and the Observability Ceiling in Video-Based Mind Wandering Detection}
\author{Anna Bodonhelyi\textsuperscript{\rm 1,2}, Mete Alp Bahadır\textsuperscript{\rm 1}, Mengdi Wang\textsuperscript{\rm 1}, Enkelejda Kasneci\textsuperscript{\rm 1,2}}
\affiliations{\textsuperscript{\rm 1}Chair for Human-Centered Technologies for Learning, Technical University of Munich\\
\textsuperscript{\rm 2}Munich Center for Machine Learning (MCML)}

\begin{document}

\maketitle

\begin{abstract}
In a classroom, a teacher notices when a student's attention drifts and responds.
Online learning removes that channel: a learner watching a recorded lecture receives no signal when their mind wanders, even though mind wandering consumes a large share of study time and predicts weaker comprehension and retention.
A decade of work has tried to rebuild this channel by detecting mind wandering from webcam video, and engagement-monitoring systems built on similar signals are being proposed for classrooms.
Progress is measured mostly through minority-class $F_1$ with a tuned decision threshold, and this metric has a trivial floor: a classifier that labels every clip as mind wandering achieves $F_1 = 2p/(1+p)$ for minority rate $p$, and published results exceed that floor only marginally.
To test whether this reflects inadequate modeling, we assemble a broad pipeline combining geometric facial features, structured behavioral ratings from a vision-language model, dense visual embeddings, all fusions, LoRA adaptation, federated training, and diffusion-based augmentation.
On two engagement datasets, which serve as a positive control, the pipeline clears the floor by up to 28.8 points at AUROC 91.2, confirming that it detects signal where signal exists.
On three mind-wandering benchmarks, no configuration significantly exceeds the floor, and AUROC of the main configurations ranges from 43.7 to 59.9.
Two label-blind human raters judging the same clips were at chance (AUROC 54.0 and 50.4).
We argue that the constraint likely lies in the construct: mind wandering is defined by attention decoupling, so a learner can be entirely off-task while appearing attentive.
A system deployed on current evidence would report the class prior as if it were a measurement, we therefore propose reporting practices and a measurement agenda to establish what video can recover.
The same pitfall applies wherever a rare internal state is inferred from behavioral sensor data.
\end{abstract}

\begin{links}
    \link{Code}{https://gitlab.lrz.de/hctl/mw-trivial-floor}
\end{links}

\section{Introduction}

In online learning, a student can lose focus entirely while appearing attentive on camera, and neither the learner nor the platform receives any signal.
Mind wandering, defined by the decoupling of attention from the environment, occupies a large share of lecture time and predicts weaker comprehension and retention \citep{gobel2008student,smallwood2006restless}.
A decade of work has sought to detect it from webcam video \cite{singh2023have,lee2022predicting}, and systems that monitor student engagement from facial video have been proposed for classroom use \cite{pabba2022intelligent}.

Progress is commonly reported through minority-class $F_1$ \cite{kuvar2023detecting}.
That metric has a floor: a classifier with no discriminative ability can reach a high $F_1$ by predicting every clip as mind wandering, because threshold tuning on imbalanced data finds exactly that solution.
Published results on the three most widely used benchmarks sit only marginally above that reference point, and whether that reflects inadequate methods or an absent signal cannot be answered without an instrument strong enough that its failure is informative.

This paper provides that instrument.
We evaluate a pipeline combining geometric facial features, structured behavioral ratings from a vision-language model, dense visual embeddings, all fusions, LoRA domain adaptation, federated training, and diffusion-based minority-class augmentation against the trivial floor, with two engagement datasets as a positive control.
The control confirms the instrument works: it clears the floor by up to 28.8 points on engagement at AUROC 91.2.
On all three mind-wandering benchmarks, no configuration significantly exceeds the floor.

Our contributions are three-fold:

\begin{itemize}
\item \textbf{A measurement result.} We make the trivial floor explicit for this literature and audit published margins against it, showing that they are small or negative on all three standard mind-wandering benchmarks, using only numbers already in print.

\item \textbf{A controlled negative result.} No configuration in a pipeline spanning three feature families, multiple fusions, domain adaptation, federated training and generative augmentation significantly exceeds the floor on any mind-wandering benchmark, while the same pipeline exceeds it by up to 28.8 points on engagement at AUROC 91.2.
The positive control makes the null interpretable.

\item \textbf{Reporting practice and a measurement agenda.} We specify what to report alongside $F_1$ and identify the experiments needed before further architectural work is warranted.
\end{itemize}

\section{Related Work}

\paragraph{Webcam-based mind wandering detection}
Automatic detection of these states has proceeded primarily through facial and gaze-based signals, motivated by the link between attention and observable physical cues \citep{fredricks2004school,smallwood2006restless}.
Webcam methods extract gaze, head pose and facial action units through OpenFace \citep{baltrusaitis2018openface}, or affective features from EmoNet \citep{toisoul2021estimation} and AffectNet \citep{mollahosseini2017affectnet}.
For mind wandering the established approaches are support vector machines over texture features \citep{bosch2019automatic} and gradient boosting over facial features \citep{lee2022predicting}, with a recent multimodal dataset adding eye tracking and physiological signals \citep{buhler2024detecting,buhler2025from}.
Beyond webcams, eye tracking is the most common modality, with fixation duration, pupil dilation and saccade frequency consistently linked to mind wandering \citep{faber2020,hutt2019automated,kuvar2023detecting}.
For engagement, recurrent architectures over these features provide the standard baselines on EngageNet \citep{singh2023have} and DAiSEE \citep{gupta2016daisee,kamath2016crowdsourced}.
Federated protocols have been applied to both tasks to avoid centralising learner video \citep{McMahan2017FedAvg,bodonhelyi2026safeguarding}.

Mind wandering is harder to label than engagement, and the difference matters for what follows.
It is a covert state whose ground truth depends on self-report, either probe-caught or self-caught \citep{schooler2011meta}, each carrying distinct biases.
A systematic review identifies sample diversity as a persistent limitation \citep{kuvar2023detecting}, and individual factors such as eyewear degrade the gaze signal these methods rely on \citep{kasneci2024introduction}.

\paragraph{Vision-language Models for learner-state analysis}
Vision-language models couple visual encoders with language models to interpret images and video through natural-language instructions \citep{Bai2025Qwen3VL}, and video-capable variants extend this to temporal reasoning \citep{Tang2024VideoLLMSurvey}. 
Recent work applies them to student engagement \cite{tian2026vision}: fine-tuned VLMs have been used to recognize engagement markers in classroom images with reported gains in cross-dataset generalization, and structured questionnaire prompting has been used to extract behavioral cues covering gaze, expression, posture and distraction on engagement corpora including EngageNet \cite{vedernikov2025vision}. 
Zero-shot benchmarking across several VLMs reports near-chance performance on individual students together with severe class collapse, where models assign the large majority of predictions to a single level \cite{goyal2026zero}.
On educational eye-tracking data, multiple VLM prompting strategies fail to outperform statistical baselines for attention detection \cite{becquet2026leveraging}.

\paragraph{Evaluation under class imbalance}
The behavior of $F_1$ under imbalance is well understood outside this application area: it has a non-zero floor determined by the class prior, is not comparable across datasets with different priors, and rewards the degenerate all-positive classifier when a threshold is tuned to maximize it \citep{lipton2014thresholding}; threshold-free alternatives such as area under the precision-recall curve reported relative to the base rate, avoid these properties \citep{saito2015precision}.
Prior work in this literature reports gains over chance, whereas $F_1^{\text{triv}}$, the score a threshold-tuned classifier without discriminative ability converges to, is the stricter reference.
Reporting such trivial baselines is advocated in NLP \cite{poliak2018hypothesis} and clinical machine learning \citep{christodoulou2019systematic}, but not yet in mind-wandering detection.

\section{What Minority-Class $\mathbf{F_1}$ Measures}
\label{sec:floor}

Consider a binary task with minority rate $p$, evaluated by $F_1$ on the minority class, with a decision threshold selected on validation data to maximize that quantity.
This is the protocol common in the mind-wandering literature and in our own experiments.
A classifier that assigns every clip to the minority class achieves recall $1$ and precision $p$, giving the floor of $F_1^{\text{triv}} = \frac{2p}{1+p}
\label{eq:floor}$.
The floor is not a pathological corner case.
It is the solution that threshold tuning finds whenever the score distribution carries no usable separation \citep{lipton2014thresholding}, because pushing the threshold toward zero monotonically increases recall while precision decays only to $p$.
Three consequences follow.

First, the floor is substantial and varies by dataset.
Table~\ref{tab:datasets} gives it for the five benchmarks used here, ranging from 9.4\% on DAiSEE to 55.0\% on Germany.
Our federated configuration reaches $F_1 = 27.9$ on DAiSEE and $F_1 = 51.0$ on Germany: against the floors of the evaluated data, the first clears its floor by 18.5 points, the second falls 4.0 points short of it, and the raw scores order the two datasets the opposite way.

Second, minority-class $F_1$ is not comparable across datasets with different priors, which makes cross-dataset claims about method behavior difficult to interpret unless the floor is subtracted.

Third, and most consequentially for this literature, a classifier at the floor is diagnosable from its precision and recall.
It exhibits recall approaching 1 with precision approaching $p$.
We use this signature throughout the results.

We therefore report three quantities alongside $F_1$ in every table: the floor, the margin $\Delta = F_1 - F_1^{\text{triv}}$, and AUROC, which is threshold-free and has a fixed chance value of 50 regardless of prior. 

\section{Methodology: The Instrument}

\begin{figure}[t]
\centering
\includegraphics[width=8cm]{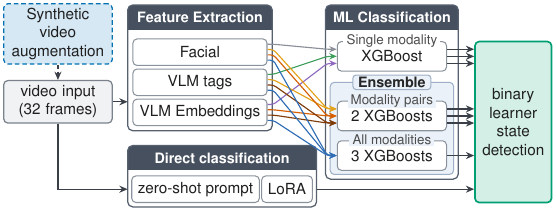}
\caption{The instrument. Three feature pathways feed a shared classifier, with all pairwise and full fusions evaluated by probability averaging.}
\label{fig:pipeline}
\end{figure}

Our aim is a pipeline strong enough that its failure carries information.
We combine three feature families, every fusion of them, domain adaptation, federated training and generative augmentation (Figure~\ref{fig:pipeline}).

\paragraph{Problem formulation}
We formulate learner-state detection as binary video classification: given a clip $\mathbf{v}$, predict $y \in \{0,1\}$ where $y{=}0$ is the minority state (mind wandering or disengagement) and $y{=}1$ is on-task behavior.

\paragraph{Geometric features}
OpenFace 2.2.0 \citep{baltrusaitis2018openface} yields a 2040-dimensional vector per clip (40 frames $\times$ 51 per-frame features) covering 18 facial action units, 6-DoF head pose, per-eye gaze vectors and detection quality metadata, following the established protocol \citep{buhler2025from,bosch2019automatic}.
This pathway represents the approach the field has used for a decade and functions as our reference point.

\paragraph{Structured behavioral ratings}
Geometric features register the shape of a behavior without its meaning.
A downward head orientation is compatible with note-taking and with phone use, distinguishing between the two is precisely what a detector requires.
We therefore prompt a vision-language model with sampled frames and a schema of observable indicators\footnote{The complete list of tags is available in our repository.}, asking it to rate each on a 1--10 integer scale and return JSON.
Separate schemas cover engagement (30 tags spanning gaze, expression, posture and off-task action \citep{fredricks2004school,kamath2016crowdsourced,singh2023have}, for example \textit{eyes\_on\_screen}, \textit{using\_phone}) and mind wandering (42 tags restricted to observable physical cues, avoiding direct inference of the internal state \citep{bosch2019automatic,lee2022predicting,buhler2025from, buhler2024detecting}, for example \textit{gaze\_direction\_changes}, \textit{head\_resting\_on\_hand}).
Scores are normalised to $[0,0.9]$ via $x = (s-1)/10$.

\paragraph{Dense visual embeddings}
A fixed schema imposes a bottleneck, since micro-expressions and relative gaze changes may not map onto any predefined tag.
We extract 2048-dimensional hidden-state embeddings from Qwen3-VL-Embedding-2B \citep{Li2026Qwen3VLEmbedding} without a task-specific instruction, giving a general visual-semantic representation.

\paragraph{Classification and fusion}
All three pathways produce fixed-length tabular representations, allowing one classifier across modalities.
We use XGBoost \citep{Chen2016XGBoost} for robustness to uninformative and heterogeneous dimensions, following prior work in this area \citep{lee2022predicting,buhler2024detecting}.
Multimodal configurations average modality probabilities with uniform weights.
A federated variant keeps raw video on device and aggregates only model updates.
Since FedAvg cannot average tree ensembles, the federated configuration uses L2-regularized logistic regression instead of XGBoost.
Each participant is one client, all clients run 100 communication rounds of local SGD, with updates aggregated by sample-count-weighted averaging \citep{McMahan2017FedAvg}.
Hyperparameters are selected by 30-trial Optuna search over subject-grouped 5-fold validation.

\paragraph{Domain adaptation}
Zero-shot prompting may be insufficient for constructs the model was not trained to recognize.
We fine-tune with LoRA \citep{hu2021lora} under 4-bit quantization \citep{dettmers2023qlora}, which allows adaptation on a single consumer GPU \citep{szep2026finetuning}, freezing the vision encoder and inserting adapters into the attention and MLP modules of the language backbone.
Training uses a question-and-answer format directing attention to observable cues before the response, with minority-class oversampling.

\begin{figure}[t]
\centering
\includegraphics[width=\columnwidth]{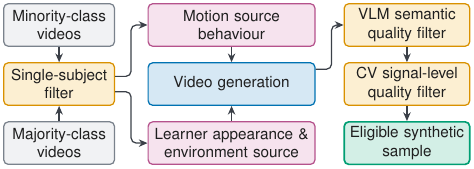}
\caption{Generative augmentation: minority-class motion and a different subject's identity are combined through video diffusion, then filtered before injection into training.}
\label{fig:augmentation}
\end{figure}

\begin{figure*}[t]
\centering
\includegraphics[width=\textwidth]{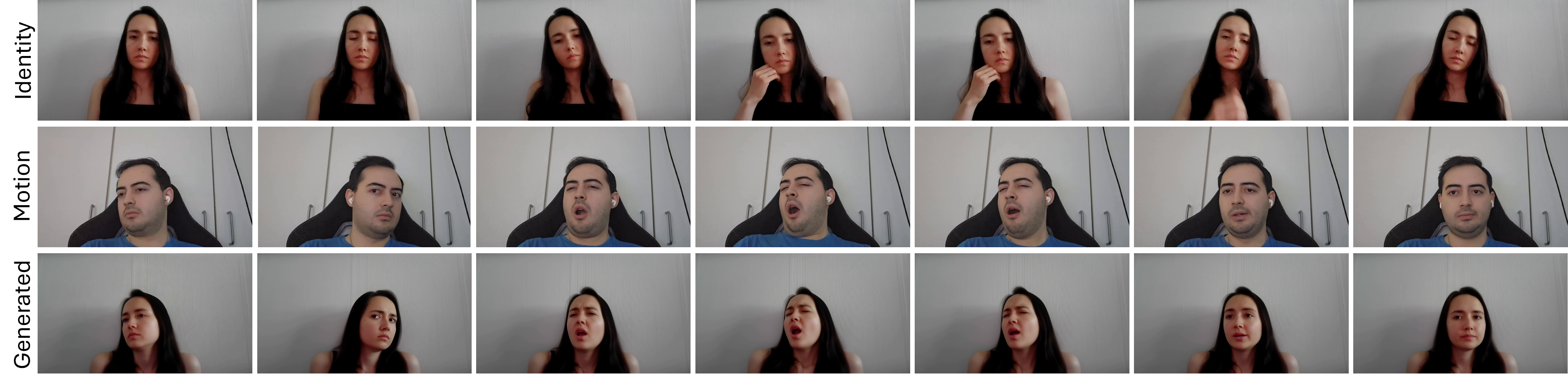}
\caption{Synthetic generation from footage of two consenting volunteers. Each row: \textit{Identity} (appearance source), \textit{Motion} (minority-class behavior donor), \textit{Generated} (result).}
\label{fig:augmentation_example}
\end{figure*}

\paragraph{Generative augmentation}
Class imbalance is the standard explanation for weak minority-class performance.
We address it at source using video diffusion \citep{blattmann2023stable} rather than standard oversampling: techniques such as SMOTE \citep{Chawla2002SMOTE} operate on fixed-length feature vectors and cannot replicate temporal dynamics \citep{Wen2020Time}, and GAN-based facial synthesis \citep{app12010527} has limited temporal coherence.
Each synthetic clip pairs a minority-class video supplying behavioral motion with a representative frame from a different subject supplying appearance, transferring the behavior onto an identity that lacks it (Figures~\ref{fig:augmentation}, \ref{fig:augmentation_example}).
Two filters gate acceptance: a VLM semantic check for a single consistent subject, a visible face, realistic appearance and absence of obvious artefacts; and a signal-level check discarding clips with frame jumps, frozen frames or unstable facial and gaze tracking.
Accepted clips pass through the same three extraction pipelines as real data and enter training in identical format.
Subject-aware balancing distributes synthetic samples in proportion to each training subject's minority-class deficit.

Two raters, blinded to source, judged 25 generated and 50 original EngageNet clips and were more accurate against ground truth on generated (88\% and 80\%) than on original clips (66\% and 70\%), suggesting that generated clips express the minority class more prototypically than real ones.

\section{Experiments}

\paragraph{Datasets}
We evaluate on five benchmarks standardised to 10-second clips with binary labels (Table~\ref{tab:datasets}), selected as the most widely used and accessible for these tasks.
EngageNet \citep{singh2023have} and DAiSEE \citep{gupta2016daisee,kamath2016crowdsourced} target engagement; Korea \citep{lee2022predicting}, Colorado \citep{bosch2019automatic} and Germany \citep{buhler2024detecting} target mind wandering.
Three are public; Colorado and Germany were obtained from their authors, since the only public mind-wandering benchmark among them, Korea, has 15 subjects, too few to support conclusions on its own.
All five are webcam recordings of learners; mind-wandering labels are self-caught in Colorado and probe-caught in Korea and Germany, and Colorado uses a reading task where the other four datasets use video watching (Table~\ref{tab:datasets}).
Binarisation follows the original authors: the lower two engagement levels of EngageNet and DAiSEE form Class~0, Germany merges Aware and Unaware Mind Wandering into Class~0, and Korea discards Skip labels.
$p$ in Table~\ref{tab:datasets} is the minority rate of the whole dataset, while $F_1^{\text{triv}}$ is the floor of the evaluated data: the predefined test split for DAiSEE and EngageNet, and the mean per-fold floor for the mind-wandering datasets.

The two groups differ in a way central to our argument.
Engagement is partly constituted by outward behavior, with its labels and its visual evidence being coupled by construction \cite{singh2023have}.
Mind wandering is defined by internal attentional decoupling and labelled by self-report, where its labels and its visual evidence are coupled only to the extent that the state happens to surface \cite{buhler2024detecting}.

\begin{table}[t]
\centering
\small
\setlength{\tabcolsep}{3.2pt}
\begin{tabular}{clrrrrrr}
\toprule
 & Dataset & Users & Samples & Class 0 & $p$ [\%] & $F_1^{\text{triv}}$ & Synth. \\
\midrule
\multirow{2}{*}{\rotatebox[origin=c]{90}{Eng.}} &
  DAiSEE    & 109 & 8570  & 501  & 5.8  & 9.4  & 2556 \\
& EngageNet & 128 & 11311 & 3518 & 31.1 & 47.6 & 1763 \\
\midrule
\multirow{3}{*}{\rotatebox[origin=c]{90}{MW}} &
  Colorado  & 130 & 3437 & 1031 & 30.0 & 46.0 & 1394 \\
& Korea     & 15  & 1220 & 206  & 16.9 & 29.0 & 613  \\
& Germany   & 77  & 939  & 355  & 37.8 & 55.0 & 0    \\
\bottomrule
\end{tabular}
\caption{Datasets, with the trivial floor. \textit{Synth.} gives generated minority-class clips used in training.}
\label{tab:datasets}
\end{table}

\paragraph{Protocol}
All splits are subject-independent, with each participant in exactly one partition.
EngageNet and DAiSEE use their predefined splits averaged over three seeds; the mind-wandering datasets use subject-independent cross-validation as in their original publications, 5-fold for Korea and 4-fold for Colorado and Germany.
We report minority-class $F_1$ with its floor and margin, precision, recall, and AUROC.
For the engagement datasets, significance against the floor is assessed by a subject-level bootstrap (5,000 replicates, with test subjects resampled once per replicate and shared across the three seeds) and Holm step-down correction over the 16 engagement configurations of Table~\ref{tab:main}, and over 54 for the added models.
For the mind-wandering datasets, where cross-validation folds share training data and are not independent samples, we use a subject-level bootstrap (5,000 replicates, resampling subjects within each outer fold) with one-sided $p$-values and Holm step-down correction over the 24 mind-wandering configurations of Table~\ref{tab:main}; for the additional models reported in Results, the correction is over the 81 additional mind-wandering configurations.

\begin{table*}[t]
\centering\scriptsize\setlength{\tabcolsep}{2.5pt}
\begin{tabular}{l rrr rrr rrr rrr rrr}
\toprule
& \multicolumn{6}{c}{\textit{Engagement (positive control)}} & \multicolumn{9}{c}{\textit{Mind wandering}} \\
\cmidrule(lr){2-7}\cmidrule(lr){8-16}
& \multicolumn{3}{c}{\textbf{DAiSEE}} & \multicolumn{3}{c}{\textbf{EngageNet}} & \multicolumn{3}{c}{\textbf{Colorado}} & \multicolumn{3}{c}{\textbf{Korea}} & \multicolumn{3}{c}{\textbf{Germany}} \\
\cmidrule(lr){2-4}\cmidrule(lr){5-7}\cmidrule(lr){8-10}\cmidrule(lr){11-13}\cmidrule(lr){14-16}
Method & $F_1$ & $\Delta$ & AUROC & $F_1$ & $\Delta$ & AUROC & $F_1$ & $\Delta$ & AUROC & $F_1$ & $\Delta$ & AUROC & $F_1$ & $\Delta$ & AUROC \\
\midrule
\textit{Floor} & 9.4 & --- & 50.0 & 47.6 & --- & 50.0 & 46.0 & --- & 50.0 & 29.0 & --- & 50.0 & 55.0 & --- & 50.0 \\
\midrule
OF          & $15.5_{\pm1.0}$ & \textbf{+6.1}  & $70.1_{\pm1.1}$ & $70.8_{\pm0.6}$ & \textbf{+23.3} & $89.7_{\pm0.0}$ & $45.3_{\pm5.2}$ & $-$0.7          & $50.2_{\pm2.0}$  & $24.9_{\pm4.3}$  & $-$4.1           & $49.2_{\pm10.6}$ & $53.3_{\pm2.2}$ & $-$1.6         & $51.3_{\pm1.5}$ \\
VLMtags    & $27.2_{\pm1.3}$ & \textbf{+17.8} & $76.5_{\pm0.3}$ & $67.3_{\pm1.1}$ & \textbf{+19.7} & $85.7_{\pm0.4}$ & $44.9_{\pm3.4}$ & $-$1.1          & $55.7_{\pm3.9}$  & $27.4_{\pm6.1}$  & $-$1.5           & $54.2_{\pm8.1}$  & $54.2_{\pm1.5}$ & $-$0.8         & $50.3_{\pm2.6}$ \\
VLMemb.    & $19.3_{\pm0.3}$ & \textbf{+9.9}  & $73.7_{\pm1.3}$ & $71.9_{\pm2.3}$ & \textbf{+24.4} & $90.0_{\pm0.5}$ & $45.3_{\pm4.9}$ & $-$0.7          & $59.9_{\pm4.2}$  & $11.8_{\pm10.1}$ & $-$17.2          & $43.7_{\pm7.1}$  & $51.5_{\pm1.7}$ & $-$3.5         & $49.6_{\pm2.2}$ \\
OF+tags     & $26.0_{\pm1.6}$ & \textbf{+16.6} & $77.3_{\pm0.7}$ & $73.6_{\pm0.5}$ & \textbf{+26.0} & $90.2_{\pm0.5}$ & $45.2_{\pm4.8}$ & $-$0.8          & $53.3_{\pm2.3}$  & $22.8_{\pm7.3}$  & $-$6.2           & $49.6_{\pm11.5}$ & $54.5_{\pm1.7}$ & $-$0.5         & $50.8_{\pm2.3}$ \\
tags+emb.   & $26.2_{\pm2.7}$ & \textbf{+16.8} & $78.8_{\pm0.6}$ & $75.5_{\pm1.3}$ & \textbf{+27.9} & $90.5_{\pm0.5}$ & $45.1_{\pm3.8}$ & $-$0.9          & $59.3_{\pm4.7}$  & $20.4_{\pm7.0}$  & $-$8.6           & $48.4_{\pm6.0}$  & $51.9_{\pm2.0}$ & $-$3.0         & $49.1_{\pm2.4}$ \\
OF+emb.     & $18.6_{\pm1.7}$ & \textbf{+9.2}  & $75.6_{\pm0.8}$ & $75.1_{\pm1.8}$ & \textbf{+27.6} & $90.9_{\pm0.5}$ & $45.6_{\pm5.5}$ & $-$0.4          & $56.5_{\pm3.7}$  & $22.7_{\pm8.0}$  & $-$6.3           & $43.7_{\pm7.0}$  & $51.7_{\pm1.2}$ & $-$3.2         & $49.9_{\pm1.8}$ \\
All         & $24.7_{\pm3.8}$ & \textbf{+15.3} & $79.4_{\pm0.6}$ & $76.4_{\pm0.5}$ & \textbf{+28.8} & $91.2_{\pm0.4}$ & $45.6_{\pm5.2}$ & $-$0.4          & $57.2_{\pm4.0}$  & $19.6_{\pm11.2}$ & $-$9.4           & $47.1_{\pm10.1}$ & $53.2_{\pm2.0}$ & $-$1.7         & $49.7_{\pm2.6}$ \\
All (FL)& $27.9_{\pm0.2}$ & \textbf{+18.5} & $77.3_{\pm0.0}$ & $75.8_{\pm1.8}$ & \textbf{+28.2} & $93.2_{\pm0.7}$ & $43.1_{\pm4.2}$ & $-$2.8          & $59.0_{\pm5.1}$  & $29.0_{\pm6.2}$  & \textbf{+0.02} & $51.4_{\pm14.4}$ & $51.0_{\pm2.8}$ & $-$4.0         & $50.1_{\pm3.5}$ \\
\bottomrule
\end{tabular}
\caption{All configurations against the trivial floor. $\Delta$ is the margin over $F_1^{\text{triv}}$; negative values mean the configuration is beaten by the all-positive classifier. AUROC chance value is 50. \textbf{Bold} marks $\Delta > 0$. Engagement datasets are the positive control. FL: federated learning (FedAvg).}
\label{tab:main}
\end{table*}

\paragraph{Implementation}
OpenFace features (OF) come from up to 300 evenly sampled frames per clip at 51 features per frame, linearly resampled to 40 frames such that original and generated video share a format.
Tags come from 4-bit quantised Qwen3-VL-8B-Instruct \citep{Bai2025Qwen3VL} over 32 uniformly sampled frames under greedy decoding.
Embeddings come from Qwen3-VL-Embedding-2B in FP16 at 3 frames per second capped at 32 frames.
XGBoost is tuned with Optuna \citep{Akiba2019Optuna} over 400 TPE trials per dataset and configuration, jointly with threshold selection over 199 candidates in $[0.01,0.99]$ on validation minority-class $F_1$, applied unchanged to test.
LoRA uses $r{=}16$, $\alpha{=}16$, dropout 0.1, 8-bit AdamW at $5{\times}10^{-5}$, cosine schedule, weight decay 0.05, effective batch size 8, at most 3000 steps with 100-step warmup, and NEFTune noise \citep{Jain2024NEFTune} at $\alpha{=}5$.
On the mind-wandering datasets, the LoRA checkpoint (saved every 200 steps) is selected on held-out training subjects of each outer fold, as the one with the highest validation minority-class $F_1$ among checkpoints with validation AUROC above 50, and the test fold is scored once.
Synthetic clips come from Wan 2.2 Fun \citep{Wan2025} through a ComfyUI \citep{ComfyUI} workflow with MediaPipe \citep{Lugaresi2019MediaPipe} motion landmarks.
From the clips that pass both filters, each training set receives synthetic clips per subject up to a minority-to-majority ratio of 1.0, with at most 40 per subject.
Germany was excluded from augmentation as the least imbalanced dataset.
All experiments were run on a 32\,GB NVIDIA GPU under Windows 11.

\section{Results}

\paragraph{Positive control: The pipeline detects engagement}
On the two engagement datasets the pipeline performs well above the floor (Table~\ref{tab:main}).
On EngageNet the full ensemble reaches $F_1 = 76.4\%$ against a floor of 47.6\%, a margin of $+28.8$ points, at AUROC 91.2, with the federated variant reaching AUROC 93.2.
On DAiSEE the best configuration reaches 27.9\% against a floor of 9.4\%, a margin of $+18.5$ points, at AUROC 77.3.
Every one of the eight configurations clears the floor on both datasets.
All 16 engagement margins are significant (subject-level bootstrap, Holm-corrected $p \leq 0.004$).
Semantic representations contribute: dense embeddings give the strongest single modality on EngageNet at 71.9\%, and fusion improves monotonically from 71.9\% through 75.5\% to 76.4\% as modalities are added.

\paragraph{The floor: No configuration significantly clears it on mind wandering}
On Colorado, Korea and Germany the same pipeline produces nothing that significantly exceeds the floor.
Of the 24 method-dataset combinations, only one lies above it, by a non-significant 0.02 points.
A subject-level bootstrap with Holm correction over the 24 configurations confirms this: no configuration's margin over the floor is significantly positive (Holm $p < 0.05$ for none).
AUROC across all 24 ranges from 43.7 to 59.9, with 18 falling below 55.
Precision and recall confirm the mechanism predicted by the floor derivation.
Across all eight configurations, precision ranges from 29.8\% to 31.7\% on Colorado (class prior 30.0\%), 9.1\% to 18.4\% on Korea (prior 16.9\%), and 36.8\% to 38.0\% on Germany (prior 37.8\%), while recall ranges from 77.7\% to 94.8\%, 26.7\% to 71.9\%, and 83.5\% to 98.0\% respectively.
On Colorado and Germany these are the signatures of threshold tuning converging on the all-positive solution, and the resulting $F_1$ values mainly describe the class prior; on Korea, precision likewise stays near the prior while recall is lower.
Of the ten sub-chance AUROC values, six arise on Korea, whose 15 subjects give cross-fold standard deviations as large as 14.4\%, and four on Germany, all within one point of 50; we attribute them to fold-level noise around chance and not to anti-correlated prediction.
One exception is worth noting: on Colorado, dense visual embeddings reach AUROC 59.9 (95\% CI [54.9, 64.0]; Holm-corrected $p = 0.005$ over the 24 configurations) where the geometric baseline sits at 50.2, yet their $F_1$ stays below the floor, so this is a weak ranking signal, not a usable detector.

\paragraph{Dataset size does not explain the mind-wandering null}
To test whether the engagement gap reflects dataset size, we cut EngageNet to 1,001 clips, between the sizes of Germany and Korea, with 30\% minority-class clips.
Of the 33 configurations (RBF-SVM, Bi-LSTM and XGBoost), 32 have a positive mean margin over the test-split floor of 46.7, and 22 clear it in all nine runs (three draws by three seeds).
Margins shrink but remain large, up to +25.3 points at AUROC 91.3 (Qwen3 features, RBF-SVM, all modalities), so data size alone does not explain the mind-wandering result.
Colorado has 130 subjects against 128 in the full EngageNet, and 3,437 clips against 1,001 in the subset, yet none of its configurations significantly clears the floor.

\paragraph{Human ceiling: label-blind raters are at chance}
Two raters, blind to labels, judged 300 mind-wandering clips (100 per dataset, balanced 50/50 between mind wandering and on-task within each dataset) on a 1--6 scale, where ratings of 4 or higher count as mind wandering.
They also marked the visible cues in each clip, from six cue categories (gaze away, eyes closing, head lowered or turned, fidgeting or self-touch, fixed unfocused stare, other, or none).
Their judgments were at chance: AUROC 54.0 and 50.4 (one-sided bootstrap $p = 0.11$ and $0.45$).
The two raters agreed more with each other (Spearman $\rho = 0.32$; 61\% binary agreement) than with the labels ($\rho = 0.07$ and $0.01$), so their behavior was consistent but did not track the reported mind wandering.
No cue differed by class (Fisher exact test, Holm-corrected).

\paragraph{Retrospective: Published results against the floor}
The pattern is not specific to our pipeline.
Table~\ref{tab:retrospective_full} places published reference scores for all five benchmarks against their floors, using only numbers already in print.
Many works report only micro or macro $F_1$ or accuracy, which the majority class dominates and which are therefore not comparable with $F_1^{\text{triv}}$.
On EngageNet the best published margin is $+14.2$ points against our $+28.8$; on DAiSEE it is $+8.0$ against our $+18.5$.
On the mind-wandering benchmarks the picture is different.
The largest published margin on each mind-wandering benchmark is $+4.2$ points on Colorado \citep{bodonhelyi2026automatic}, $+7.1$ points on Korea \citep{lee2022predicting} and $+12.8$ points on Germany \citep{bodonhelyi2026safeguarding}.
The Colorado and Germany results are computed against floors of 54.5\% and 42.9\%, where ours gives 46.0\% and 55.0\%, so they are not directly comparable with our results.

This is not a criticism of prior work, which follows the conventions of the area.
It shows that the reported margins, never before quantified against the floor, are closer to a sequence of null findings than to incremental progress.

\begin{table}[t]
\centering
\small
\setlength{\tabcolsep}{4pt}
\begin{tabular}{clrrr>{\raggedright\arraybackslash}p{3.1cm}}
\toprule
& Dataset & $F_1^{\text{triv}}$ & $F_1$ & $\Delta$ & Reference \\
\midrule
\multirow{7}{*}{\rotatebox[origin=c]{90}{\textit{Engagement}}} &
  \multirow{5}{*}{DAiSEE}    & 9.4 & 27.9 & $+18.5$ & Ours \\
           &  & 11.0 & 19.0 & $+8.0$ & \citet{joshi2022advanced} \\
           &  & 9.3 & 0 & $-9.3$ & \citet{bachtiar2024engagement}* \\
          &  & 9.4 & 4.4 & $-5.0$ &  \citet{rianto2025engagement}* \\
          &  & 9.4 & 0 & $-9.4$ & \citet{mandia2023recognition}* \\
\addlinespace
& \multirow{2}{*}{EngageNet} & 47.6 & 76.4 & $+28.8$ & Ours \\
&                            & 47.4 & 61.6 & $+14.2$ & \citet{bodonhelyi2026safeguarding} \\
\midrule
\multirow{13}{*}{\rotatebox[origin=c]{90}{\textit{Mind wandering}}} &
  \multirow{5}{*}{Colorado}  & 46.0 & 45.6 & $-0.4$  & Ours \\
&                            & 46.3 & 48.1 & $+1.8$  & \citet{bodonhelyi2026safeguarding} \\
&                            & 54.5 & 58.7 & $+4.2$  & \citet{bodonhelyi2026automatic} \\
&                            & 46.2 & 45.9 & $-0.3$  & \citet{buhler2025from} \\
&                            & 46.7 & 42.1 & $-4.6$  & \citet{bosch2019automatic} \\
\addlinespace
& \multirow{5}{*}{Korea}     & 29.0 & 29.0 & $+0.02$ & Ours \\
&                            & 28.9 & 24.8 & $-4.1$  & \citet{bodonhelyi2026safeguarding} \\
&                            & 39.1 & 42.6 & $+3.5$  & \citet{bodonhelyi2026automatic} \\
&                            & 28.9 & 36.0 & $+7.1$  & \citet{lee2022predicting} \\
&                            & 28.9 & 30.0 & $+1.1$  & \citet{jimaging10050097} \\
\addlinespace
& \multirow{4}{*}{Germany}   & 55.0 & 54.5 & $-0.5$  & Ours \\
&                            & 42.9 & 55.7 & $+12.8$ & \citet{bodonhelyi2026safeguarding} \\
&                            & 57.7 & 61.2 & $+3.5$  & \citet{bodonhelyi2026automatic} \\
&                            & 56.4 & 58.0 & $+1.6$  & \citet{buhler2024detecting} \\
\bottomrule
\end{tabular}
\caption{Published results against the trivial floor. $\Delta$ is the margin over $F_1^{\text{triv}}$. For Germany, only video-only results are included. *: $F_1$ recalculated from the published four-class confusion matrix.}
\label{tab:retrospective_full}
\end{table}

\subsection{Does additional capacity help?}

Three targeted interventions were evaluated to reduce the performance gap.
None yields a reliable improvement on mind wandering.

\paragraph{Additional models and classifiers.}
We added three components to test whether the null depends on the model family: Gemma 4 as a second VLM family, an RBF-SVM \citep{bosch2019automatic}, and a Bi-LSTM over OpenFace sequences \citep{singh2023have}.
Gemma 4 tags come from gemma-4-E4B-it in BF16 with the same 32 frames, tag schema, prompt and greedy decoding as Qwen3-VL, and Gemma embeddings are 768-dimensional EmbeddingGemma vectors computed at 3 fps.
Across these additions, 53 of 54 engagement margins are significant, with margins up to +30.0 points.
The Bi-LSTM on OpenFace sequences has margins of +6.9 on DAiSEE and +23.9 on EngageNet, both significant, and $-$2.5, $-$3.3 and $-$9.9 on Colorado, Germany and Korea.
On the mind-wandering datasets, none of the 81 margins is significant, and the largest is +1.9 (Colorado, RBF-SVM with Gemma 4 features on OpenFace and embeddings); its margin is not significant (Holm-corrected $p = 1.000$ over the 81 mind-wandering configurations), and its AUROC of 56.3 is not either (Holm-corrected $p = 0.532$).
Only two AUROCs are significant, both from Colorado Qwen3 embeddings with RBF-SVM (58.6 alone, 58.4 with OpenFace; Holm-corrected $p = 0.048$ and $0.016$), with negative margins.

\paragraph{Domain adaptation.} Table~\ref{tab:lora} compares base and LoRA-adapted models.
For direct classification LoRA raises $F_1$ on both engagement datasets, EngageNet from 40.5\% to 77.4\% with AUROC rising from 53.4 to 92.5, while on DAiSEE AUROC is unchanged (66.8 to 66.3), so the gain there reflects a shifted decision rule rather than better discrimination.
On the mind-wandering datasets no adapted configuration reaches the floor: direct classification stays 9.6 to 12.6 points below it, and tags from the adapted model stay at most 1.8 points below it (subject-level bootstrap, Holm-corrected $p = 1.000$ for all six margins).
For tag extraction the picture diverges: DAiSEE degrades by 8.0 points, EngageNet improves by 5.8 points, and the three mind-wandering datasets move by less than 1 point in $F_1$.
As the effect is dataset-dependent, reusing an adapted checkpoint for feature extraction should be validated per dataset.

\begin{table}[htbp]
    \centering
    \scriptsize
    \setlength{\tabcolsep}{1.9pt}
    \renewcommand{\arraystretch}{1.18}
    \begin{tabular}{c l l rrrrr}
        \hline
          \multicolumn{2}{c}{\textbf{Method}} & & \textbf{DAiSEE} & \textbf{Eng.Net} & \textbf{Colorado} & \textbf{Korea} & \textbf{Germany} \\
        \hline
        \multirow{6}{*}{\rotatebox[origin=c]{90}{\textbf{Direct class.}}}
         & \multirow{3}{*}{Qwen3} & $F_1$ & $11.8_{\pm0.0}$ & $40.5_{\pm0.3}$ & $38.0_{\pm5.2}$ & $20.7_{\pm9.0}$ & $19.4_{\pm3.0}$ \\
         & & $\Delta$ & +2.4 & $-$7.1 & \textbf{$-$8.0} & \textbf{$-$8.3} & $-$35.6 \\
         & & AUROC & $66.8_{\pm0.1}$ & $53.4_{\pm0.0}$ & $58.7_{\pm3.6}$ & $46.1_{\pm10.2}$ & $54.5_{\pm3.1}$ \\
        \cline{3-8}
         & Qwen3 & $F_1$ & $21.0_{\pm0.7}$ & $77.4_{\pm0.0}$ & $33.3_{\pm13.7}$ & $16.9_{\pm10.9}$ & $45.3_{\pm15.1}$ \\
         & +LoRA & $\Delta$ & \textbf{+11.6} & \textbf{+29.9} & $-$12.6 & $-$12.1 & \textbf{$-$9.6} \\
         &  & AUROC & $66.3_{\pm0.2}$ & $92.5_{\pm0.0}$ & $59.5_{\pm5.0}$ & $42.1_{\pm8.5}$ & $48.5_{\pm1.9}$ \\
        \hline
        \multirow{6}{*}{\rotatebox[origin=c]{90}{\textbf{VLM tags}}}
         & \multirow{3}{*}{Qwen3} & $F_1$ & $27.2_{\pm1.3}$ & $67.3_{\pm1.1}$ & $44.9_{\pm3.4}$ & $27.4_{\pm6.1}$ & $54.2_{\pm1.5}$ \\
         & & $\Delta$ & \textbf{+17.8} & +19.7 & $-$1.1 & \textbf{$-$1.5} & $-$0.8 \\
         & & AUROC & $76.5_{\pm0.3}$ & $85.7_{\pm0.4}$ & $55.7_{\pm3.9}$ & $54.2_{\pm8.1}$ & $50.3_{\pm2.6}$ \\
        \cline{3-8}
         & Qwen3 & $F_1$ & $19.2_{\pm0.4}$ & $73.1_{\pm0.3}$ & $45.6_{\pm4.2}$ & $27.2_{\pm2.9}$ & $54.3_{\pm2.3}$ \\
         & +LoRA & $\Delta$ & +9.8 & \textbf{+25.5} & \textbf{$-$0.3} & $-$1.8 & \textbf{$-$0.7} \\
         &  & AUROC & $66.9_{\pm0.6}$ & $88.0_{\pm0.1}$ & $54.7_{\pm4.9}$ & $44.5_{\pm0.5}$ & $53.2_{\pm2.3}$ \\
        \hline
    \end{tabular}
    \renewcommand{\arraystretch}{1.0}
    \caption{Base vs.\ LoRA-adapted Qwen3-VL for direct classification and tag extraction (\%). \textbf{Bold} marks the higher $\Delta$ of each base and LoRA pair.}
    \label{tab:lora}
\end{table}

\paragraph{Generative augmentation.} Augmentation produces no consistent improvement on any dataset (Table~\ref{tab:aug}).
On the mind-wandering datasets, changes relative to the matched non-augmented baseline are within the range of variance.
On EngageNet the best augmented configuration (76.9\%) exceeds the matched baseline (75.5\%) by 1.4 points; on DAiSEE it falls 0.9 points short.
Motion transfer synthesises only the visible proxies of mind wandering, not the cognitive state itself, so every generated clip carries an inferred label rather than a measured one.
Where the visible proxies are weakly coupled to the state, which is the situation these results describe, augmenting with proxies adds variance without adding evidence.

\begin{table}[t]
\centering
\scriptsize
\setlength{\tabcolsep}{3pt}
\begin{tabular}{c c l l rrrr}
\toprule
& & \textbf{Method} & & \textbf{DAiSEE} & \textbf{EngageNet} & \textbf{Colorado} & \textbf{Korea} \\
\midrule
\multirow{3}{*}{\rotatebox[origin=c]{90}{Base}}
 & & \textbf{Matched} & $F_1$ & $26.2_{\pm 2.7}$ & $75.5_{\pm 1.3}$ & $45.1_{\pm 3.8}$ & $20.4_{\pm 7.0}$ \\
 & & \textbf{config.} & $\Delta$ & \textbf{+16.8} & +27.9 & $-$0.9 & $-$8.6 \\
 & & tags+emb. & AUROC & $78.8_{\pm0.6}$ & $90.5_{\pm0.5}$ & $59.3_{\pm4.7}$ & $48.4_{\pm6.0}$ \\
\midrule
\multirow{12}{*}{\rotatebox[origin=c]{90}{Augmented}}
 & \multirow{9}{*}{\rotatebox[origin=c]{90}{\textbf{Modality Pairs}}}
 & OF+
   & $F_1$ & $23.7_{\pm 0.6}$ & $74.0_{\pm 0.2}$ & $44.0_{\pm 3.0}$ & $23.3_{\pm 10.1}$ \\
 & & tags & $\Delta$ & +14.3 & +26.4 & $-$2.0 & $-$5.7 \\
 & & & AUROC & $74.1_{\pm0.5}$ & $90.6_{\pm0.3}$ & $53.5_{\pm4.6}$ & $52.2_{\pm9.2}$ \\
\cmidrule(lr){3-8}
 & & tags+
   & $F_1$ & $25.3_{\pm 2.1}$ & $76.9_{\pm 0.9}$ & $45.6_{\pm 5.1}$ & $26.4_{\pm 4.3}$ \\
 & & emb. & $\Delta$ & +15.9 & \textbf{+29.3} & \textbf{$-$0.4} & \textbf{$-$2.6} \\
 & & & AUROC & $76.2_{\pm1.1}$ & $90.7_{\pm0.3}$ & $58.6_{\pm3.0}$ & $47.1_{\pm7.7}$ \\
\cmidrule(lr){3-8}
 & & OF+
   & $F_1$ & $23.2_{\pm 1.4}$ & $75.1_{\pm 1.2}$ & $43.5_{\pm 4.1}$ & $20.1_{\pm 11.0}$ \\
 & & emb. & $\Delta$ & +13.8 & +27.5 & $-$2.5 & $-$8.9 \\
 & & & AUROC & $75.5_{\pm2.0}$ & $91.9_{\pm0.3}$ & $55.6_{\pm2.9}$ & $45.2_{\pm4.5}$ \\
\cmidrule(lr){2-8}
 & \multirow{3}{*}{\rotatebox[origin=c]{90}{\textbf{All}}}
 & ALL 
   & $F_1$ & $22.8_{\pm 0.3}$ & $76.5_{\pm 0.7}$ & $43.7_{\pm 3.4}$ & $19.2_{\pm 9.7}$ \\
 & & (avg.) & $\Delta$ & +13.4 & +28.9 & $-$2.3 & $-$9.8 \\
 & & & AUROC & $76.7_{\pm1.2}$ & $92.1_{\pm0.3}$ & $56.7_{\pm3.5}$ & $48.8_{\pm6.8}$ \\
\bottomrule
\end{tabular}
\caption{Augmented vs.\ matched configuration (in \%).}
\label{tab:aug}
\end{table}

\section{Discussion: The Observability Ceiling}

A pipeline that detects engagement at AUROC 91 detects mind wandering at AUROC near 50, and no intervention changes that.
We attribute the constraint primarily to the construct: mind wandering is defined by the decoupling of attention from the environment \citep{smallwood2006restless,schooler2011meta}, so a learner can appear entirely attentive throughout an episode, while engagement is partly constituted by outward behavior.
Two further factors compound this: self-report labels reflect post-hoc recall of an internal state, introducing unmeasured noise, and binarizing graded annotations discards potentially informative signal.
We are not claiming that video-based mind wandering detection is impossible, but that current benchmarks do not demonstrate it, most reported margins are small relative to the trivial baseline, and the field lacks the measurements needed to know what is achievable.
Non-significance after correction does not establish absence; the bootstrap intervals bound how large any undetected margin can be.

\paragraph{What to report.}
Any result on these benchmarks should state the trivial floor and the margin over it, report at least one threshold-free measure, and report precision and recall such that threshold convergence to the all-positive classifier is detectable.
Where a tuned threshold is used, the selected value and the predicted class distribution belong in the paper.

\paragraph{What to measure next.}
Our human raters were at chance on the same clips, which offers preliminary support for the observability hypothesis but leaves two questions open.
A label reliability study, using datasets with repeated or multi-modal ground truth, would bound the noise the self-report protocol introduces.
A stratified analysis separating episodes with visible behavioral correlates from episodes without would test the observability hypothesis directly, and identify the subset of mind wandering that video can detect.

\paragraph{What follows for practice.}
Deploying a mind-wandering detector today would present the class prior as a measurement, a concrete harm wherever estimates inform intervention or a learner's attentional beliefs.
Engagement detection clears the floor by a wide margin under the same instrument, so applications targeting observable disengagement remain on firmer ground, and the measurements that would establish what video can recover are specifiable and achievable.

\section{Limitations}

All evaluations are within-dataset, transfer across recording conditions, camera setups and populations remains open, and fairness across demographic groups was not evaluated.
Korea contributes 15 subjects, small enough that cross-fold variance exceeds the effects under discussion, therefore we treat it as corroborating evidence only.
The accuracy of the VLM tags against human judgements has not yet been measured.
The human study is small (two untrained raters, 300 clips): its intervals do not exclude a modest above-chance signal, and it does not establish a ceiling for trained observers.
Generated clips may express the minority class more prototypically than real footage, so augmented training data may not reflect the natural behavior distribution.

\section{Conclusion}

Minority-class $F_1$ under threshold tuning has a floor that scales with the class prior, and of the eleven published mind-wandering margins, nine lie within five points of it and three fall below it.
No configuration of our pipeline significantly clears the floor on any mind-wandering benchmark, while the same pipeline clears it on both engagement datasets, so the null is not the result of a pipeline that fails to learn.
Together with human raters at chance on the same clips, this is consistent with a limit on what video reveals about mind wandering, although the contrast does not isolate observability, since engagement labels are assigned by observers while mind-wandering labels are self-reported.
Before further architectural work on this task, the field needs a bound on self-report label noise and a stratified analysis separating episodes that surface from those that do not.
Those measurements would establish what video can recover, and they would tell developers of adaptive learning systems which applications the technology can currently carry.
The problem extends beyond this application: wherever a rare internal state is inferred from behavioral sensors, as in affect recognition, symptom detection from wearables or driver monitoring, the same protocol produces the same floor and the same risk of mistaking the class prior for a detection result.
Reporting the floor requires only one additional column per results table.
Until this becomes standard practice, genuine progress in these areas will remain difficult to distinguish from the class priors of the benchmark datasets.

\section{Ethics Statement}
The augmentation example in Figure~\ref{fig:augmentation_example} uses footage recorded by two individuals who volunteered for this purpose and provided written consent for publication.
Synthetic clips are generated solely for feature extraction during training and are not released or retained beyond that use.

\bibliography{aaai2027}

\begin{thebibliography}{51}
\providecommand{\natexlab}[1]{#1}

\bibitem[{Akiba et~al.(2019)Akiba, Sano, Yanase, Ohta, and
  Koyama}]{Akiba2019Optuna}
Akiba, T.; Sano, S.; Yanase, T.; Ohta, T.; and Koyama, M. 2019.
\newblock Optuna: A Next-generation Hyperparameter Optimization Framework.
\newblock In \emph{Proceedings of the 25th ACM SIGKDD International Conference
  on Knowledge Discovery and Data Mining}, 2623--2631.

\bibitem[{Anh et~al.(2024)Anh, Bach, Tu, Kamioka, and Tan}]{jimaging10050097}
Anh, N. T.~L.; Bach, N.~G.; Tu, N. T.~T.; Kamioka, E.; and Tan, P.~X. 2024.
\newblock SVD-Based Mind-Wandering Prediction from Facial Videos in Online
  Learning.
\newblock \emph{Journal of Imaging}, 10(5).

\bibitem[{Bachtiar, Mutiar~Mahesa, and Cooper(2024)}]{bachtiar2024engagement}
Bachtiar, F.~A.; Mutiar~Mahesa, A.; and Cooper, E.~W. 2024.
\newblock Engagement Level Detection Using Facial Extraction and Multi-Stacked
  Convolutional Neural Network in e-Learning Settings.
\newblock In \emph{2024 12th Electrical Power, Electronics, Communications,
  Controls and Informatics Seminar (EECCIS)}, 208--213.

\bibitem[{Bai et~al.(2025)}]{Bai2025Qwen3VL}
Bai, S.; et~al. 2025.
\newblock {Qwen3-VL} Technical Report.
\newblock ArXiv preprint arXiv:2511.21631, arXiv:2511.21631.

\bibitem[{Baltrusaitis et~al.(2018)Baltrusaitis, Zadeh, Lim, and
  Morency}]{baltrusaitis2018openface}
Baltrusaitis, T.; Zadeh, A.; Lim, Y.~C.; and Morency, L.-P. 2018.
\newblock Openface 2.0: Facial behavior analysis toolkit.
\newblock In \emph{2018 13th IEEE international conference on automatic face \&
  gesture recognition (FG 2018)}, 59--66. IEEE.

\bibitem[{Becquet et~al.(2026)Becquet, Lall{\'e}, Luengo, and
  Abou-Hassan}]{becquet2026leveraging}
Becquet, G.; Lall{\'e}, S.; Luengo, V.; and Abou-Hassan, A. 2026.
\newblock Leveraging Vision-Language Models to Detect Attention in Educational
  Videos.
\newblock \emph{arXiv preprint arXiv:2605.20211}.

\bibitem[{Blattmann et~al.(2023)Blattmann, Dockhorn, Kulal, Mendelevitch,
  Kilian, Lorenz, Levi, English, Voleti, Letts et~al.}]{blattmann2023stable}
Blattmann, A.; Dockhorn, T.; Kulal, S.; Mendelevitch, D.; Kilian, M.; Lorenz,
  D.; Levi, Y.; English, Z.; Voleti, V.; Letts, A.; et~al. 2023.
\newblock Stable video diffusion: Scaling latent video diffusion models to
  large datasets.
\newblock \emph{arXiv preprint arXiv:2311.15127}.

\bibitem[{Bodonhelyi et~al.(2027)Bodonhelyi, Curinier, Bühler, Anders, Rausch,
  Huff, Trautwein, Ewerth, Gerjets, and Kasneci}]{bodonhelyi2026automatic}
Bodonhelyi, A.; Curinier, A.; Bühler, B.; Anders, G.; Rausch, L.; Huff, M.;
  Trautwein, U.; Ewerth, R.; Gerjets, P.; and Kasneci, E. 2027.
\newblock Automatic mind wandering detection in educational settings: A
  systematic review and multimodal benchmarking.
\newblock \emph{Computers \& Education}, 258: 105781.

\bibitem[{Bodonhelyi et~al.(2026)Bodonhelyi, Wang, Bozkir, B{\"u}hler, and
  Kasneci}]{bodonhelyi2026safeguarding}
Bodonhelyi, A.; Wang, M.; Bozkir, E.; B{\"u}hler, B.; and Kasneci, E. 2026.
\newblock Safeguarding Privacy: Privacy-Preserving Detection of Mind Wandering
  and Disengagement Using Federated Learning in Online Education.
\newblock \emph{arXiv preprint arXiv:2602.09904}.

\bibitem[{Bosch and D'Mello(2021)}]{bosch2019automatic}
Bosch, N.; and D'Mello, S.~K. 2021.
\newblock Automatic Detection of Mind Wandering from Video in the Lab and in
  the Classroom.
\newblock \emph{IEEE Transactions on Affective Computing}, 12(4): 974--988.

\bibitem[{B{\"u}hler et~al.(2024)B{\"u}hler, Bozkir, Deininger, Goldberg,
  Gerjets, Trautwein, and Kasneci}]{buhler2024detecting}
B{\"u}hler, B.; Bozkir, E.; Deininger, H.; Goldberg, P.; Gerjets, P.;
  Trautwein, U.; and Kasneci, E. 2024.
\newblock Detecting Aware and Unaware Mind Wandering During Lecture Viewing: A
  Multimodal Machine Learning Approach Using Eye Tracking, Facial Videos and
  Physiological Data.
\newblock In \emph{Proceedings of the 26th International Conference on
  Multimodal Interaction}, 244--253.

\bibitem[{B{\"u}hler et~al.(2025)B{\"u}hler, Bozkir, Goldberg, S{\"u}mer,
  D’Mello, Gerjets, Trautwein, and Kasneci}]{buhler2025from}
B{\"u}hler, B.; Bozkir, E.; Goldberg, P.; S{\"u}mer, {\"O}.; D’Mello, S.;
  Gerjets, P.; Trautwein, U.; and Kasneci, E. 2025.
\newblock From the lab to the wild: Examining generalizability of video-based
  mind wandering detection.
\newblock \emph{International Journal of Artificial Intelligence in Education},
  35(2): 823--857.

\bibitem[{Chawla et~al.(2002)Chawla, Bowyer, Hall, and
  Kegelmeyer}]{Chawla2002SMOTE}
Chawla, N.~V.; Bowyer, K.~W.; Hall, L.~O.; and Kegelmeyer, W.~P. 2002.
\newblock {SMOTE}: synthetic minority over-sampling technique.
\newblock \emph{Journal of Artificial Intelligence Research}, 16: 321--357.

\bibitem[{Chen and Guestrin(2016)}]{Chen2016XGBoost}
Chen, T.; and Guestrin, C. 2016.
\newblock {XGBoost}: A Scalable Tree Boosting System.
\newblock In \emph{Proceedings of the 22nd ACM SIGKDD International Conference
  on Knowledge Discovery and Data Mining}, 785--794.

\bibitem[{Christodoulou et~al.(2019)Christodoulou, Ma, Collins, Steyerberg,
  Verbakel, and Van~Calster}]{christodoulou2019systematic}
Christodoulou, E.; Ma, J.; Collins, G.~S.; Steyerberg, E.~W.; Verbakel, J.~Y.;
  and Van~Calster, B. 2019.
\newblock A systematic review shows no performance benefit of machine learning
  over logistic regression for clinical prediction models.
\newblock \emph{Journal of clinical epidemiology}, 110: 12--22.

\bibitem[{{Comfy Org}(2026)}]{ComfyUI}
{Comfy Org}. 2026.
\newblock {ComfyUI}: A Powerful and Modular Diffusion Model GUI and Backend.
\newblock Software.

\bibitem[{Dettmers et~al.(2023)Dettmers, Pagnoni, Holtzman, and
  Zettlemoyer}]{dettmers2023qlora}
Dettmers, T.; Pagnoni, A.; Holtzman, A.; and Zettlemoyer, L. 2023.
\newblock {QLoRA}: Efficient Finetuning of Quantized {LLMs}.
\newblock In \emph{Advances in Neural Information Processing Systems}.

\bibitem[{Faber et~al.(2020)Faber, Krasich, Bixler, Brockmole, and
  D'Mello}]{faber2020}
Faber, M.; Krasich, K.; Bixler, R.~E.; Brockmole, J.~R.; and D'Mello, S.~K.
  2020.
\newblock The eye–mind wandering link: Identifying gaze indices of mind
  wandering across tasks.
\newblock \emph{Journal of Experimental Psychology: Human Perception and
  Performance}, 46(10): 1201--1221.

\bibitem[{Fredricks, Blumenfeld, and Paris(2004)}]{fredricks2004school}
Fredricks, J.~A.; Blumenfeld, P.~C.; and Paris, A.~H. 2004.
\newblock School engagement: Potential of the concept, state of the evidence.
\newblock \emph{Review of educational research}, 74(1): 59--109.

\bibitem[{Gobel(2008)}]{gobel2008student}
Gobel, P. 2008.
\newblock Student off-task behavior and motivation in the CALL classroom.
\newblock \emph{International Journal of Pedagogies and Learning}, 4(4): 4--18.

\bibitem[{Goyal, Shah, and Rao(2026)}]{goyal2026zero}
Goyal, A.; Shah, K.~N.; and Rao, K. V.~V. 2026.
\newblock Zero-Shot Vision-Language Models for Classroom Engagement
  Recognition: A Benchmark Study of Prompt Sensitivity and Cross-Dataset
  Generalization.
\newblock \emph{arXiv preprint arXiv:2606.21861}.

\bibitem[{Gupta et~al.(2016)Gupta, D'Cunha, Awasthi, and
  Balasubramanian}]{gupta2016daisee}
Gupta, A.; D'Cunha, A.; Awasthi, K.; and Balasubramanian, V. 2016.
\newblock Daisee: Towards user engagement recognition in the wild.
\newblock \emph{arXiv preprint arXiv:1609.01885}.

\bibitem[{Hu et~al.(2022)Hu, Shen, Wallis, Allen-Zhu, Li, Wang, Wang, and
  Chen}]{hu2021lora}
Hu, E.~J.; Shen, Y.; Wallis, P.; Allen-Zhu, Z.; Li, Y.; Wang, S.; Wang, L.; and
  Chen, W. 2022.
\newblock {LoRA}: Low-Rank Adaptation of Large Language Models.
\newblock In \emph{International Conference on Learning Representations}.

\bibitem[{Hutt et~al.(2019)Hutt, Krasich, Mills, Bosch, White, Brockmole, and
  D’Mello}]{hutt2019automated}
Hutt, S.; Krasich, K.; Mills, C.; Bosch, N.; White, S.; Brockmole, J.~R.; and
  D’Mello, S.~K. 2019.
\newblock Automated gaze-based mind wandering detection during computerized
  learning in classrooms.
\newblock \emph{User Modeling and User-Adapted Interaction}, 29(4): 821--867.

\bibitem[{Jain et~al.(2024)Jain, Chiang, Wen, Kirchenbauer, Chu, Somepalli,
  Bartoldson, Kailkhura, Schwarzschild, Saha, Goldblum, Geiping, and
  Goldstein}]{Jain2024NEFTune}
Jain, N.; Chiang, P.-y.; Wen, Y.; Kirchenbauer, J.; Chu, H.-M.; Somepalli, G.;
  Bartoldson, B.; Kailkhura, B.; Schwarzschild, A.; Saha, A.; Goldblum, M.;
  Geiping, J.; and Goldstein, T. 2024.
\newblock {NEFTune}: Noisy Embeddings Improve Instruction Finetuning.
\newblock In \emph{International Conference on Learning Representations}.

\bibitem[{Joshi et~al.(2022)Joshi, Beecken, Bah, Steinicke, and
  Degner}]{joshi2022advanced}
Joshi, N.; Beecken, N.; Bah, H.; Steinicke, F.; and Degner, J. 2022.
\newblock Advanced Emotion Analytics of Virtual Group Meetings involving
  Intelligent Virtual Agents.
\newblock In \emph{2022 IEEE Conference on Virtual Reality and 3D User
  Interfaces Abstracts and Workshops (VRW)}, 344--350.

\bibitem[{Kamath, Biswas, and Balasubramanian(2016)}]{kamath2016crowdsourced}
Kamath, A.; Biswas, A.; and Balasubramanian, V. 2016.
\newblock A crowdsourced approach to student engagement recognition in
  e-learning environments.
\newblock In \emph{2016 IEEE Winter Conference on Applications of Computer
  Vision (WACV)}, 1--9. IEEE.

\bibitem[{Kasneci et~al.(2024)Kasneci, Gao, Ozdel, Maquiling, Thaqi, Lau, Rong,
  Kasneci, and Bozkir}]{kasneci2024introduction}
Kasneci, E.; Gao, H.; Ozdel, S.; Maquiling, V.; Thaqi, E.; Lau, C.; Rong, Y.;
  Kasneci, G.; and Bozkir, E. 2024.
\newblock Introduction to eye tracking: A hands-on tutorial for students and
  Practitioners.
\newblock \emph{arXiv preprint arXiv:2404.15435}.

\bibitem[{Kuvar et~al.(2023)Kuvar, Kam, Hutt, and Mills}]{kuvar2023detecting}
Kuvar, V.; Kam, J.~W.; Hutt, S.; and Mills, C. 2023.
\newblock Detecting when the mind wanders off task in real-time: An overview
  and systematic review.
\newblock In \emph{Proceedings of the 25th international conference on
  multimodal interaction}, 163--173.

\bibitem[{Lee et~al.(2022)Lee, Kim, Park, Kim, and Lee}]{lee2022predicting}
Lee, T.; Kim, D.; Park, S.; Kim, D.; and Lee, S.-J. 2022.
\newblock Predicting Mind-Wandering with Facial Videos in Online Lectures.
\newblock In \emph{Proceedings of the IEEE/CVF Conference on Computer Vision
  and Pattern Recognition}, 2104--2113.

\bibitem[{Li et~al.(2026)Li, Zhang, Long, Chen, Song, Bai, Yang, Xie, Yang,
  Liu, Zhou, and Lin}]{Li2026Qwen3VLEmbedding}
Li, M.; Zhang, Y.; Long, D.; Chen, K.; Song, S.; Bai, S.; Yang, Z.; Xie, P.;
  Yang, A.; Liu, D.; Zhou, J.; and Lin, J. 2026.
\newblock {Qwen3-VL-Embedding} and {Qwen3-VL-Reranker}: A Unified Framework for
  State-of-the-Art Multimodal Retrieval and Ranking.
\newblock ArXiv preprint arXiv:2601.04720, arXiv:2601.04720.

\bibitem[{Lipton, Elkan, and Narayanaswamy(2014)}]{lipton2014thresholding}
Lipton, Z.~C.; Elkan, C.; and Narayanaswamy, B. 2014.
\newblock Thresholding classifiers to maximize F1 score.
\newblock \emph{arXiv preprint arXiv:1402.1892}.

\bibitem[{Lugaresi et~al.(2019)Lugaresi, Tang, Nash, McClanahan, Uboweja, Hays,
  Zhang, Chang, Yong, Lee, Chang, Hua, Georg, and
  Grundmann}]{Lugaresi2019MediaPipe}
Lugaresi, C.; Tang, J.; Nash, H.; McClanahan, C.; Uboweja, E.; Hays, M.; Zhang,
  F.; Chang, C.-L.; Yong, M.~G.; Lee, J.; Chang, W.-T.; Hua, W.; Georg, M.; and
  Grundmann, M. 2019.
\newblock MediaPipe: A Framework for Building Perception Pipelines.
\newblock ArXiv preprint arXiv:1906.08172.

\bibitem[{Ma et~al.(2022)Ma, Li, Ni, Huang, and Zhang}]{app12010527}
Ma, F.; Li, Y.; Ni, S.; Huang, S.-L.; and Zhang, L. 2022.
\newblock Data Augmentation for Audio-Visual Emotion Recognition with an
  Efficient Multimodal Conditional GAN.
\newblock \emph{Applied Sciences}, 12(1).

\bibitem[{Mandia, Singh, and Mitharwal(2023)}]{mandia2023recognition}
Mandia, S.; Singh, K.; and Mitharwal, R. 2023.
\newblock Recognition of student engagement in classroom from affective states.
\newblock \emph{International Journal of Multimedia Information Retrieval},
  12(2): 18.

\bibitem[{McMahan et~al.(2017)McMahan, Moore, Ramage, Hampson, and
  Arcas}]{McMahan2017FedAvg}
McMahan, H.~B.; Moore, E.; Ramage, D.; Hampson, S.; and Arcas, B. A.~y. 2017.
\newblock Communication-Efficient Learning of Deep Networks from Decentralized
  Data.
\newblock In \emph{Proceedings of the 20th International Conference on
  Artificial Intelligence and Statistics}, 1273--1282.

\bibitem[{Mollahosseini, Hasani, and Mahoor(2017)}]{mollahosseini2017affectnet}
Mollahosseini, A.; Hasani, B.; and Mahoor, M.~H. 2017.
\newblock Affectnet: A database for facial expression, valence, and arousal
  computing in the wild.
\newblock \emph{IEEE Transactions on Affective Computing}, 10(1): 18--31.

\bibitem[{Pabba and Kumar(2022)}]{pabba2022intelligent}
Pabba, C.; and Kumar, P. 2022.
\newblock An intelligent system for monitoring students' engagement in large
  classroom teaching through facial expression recognition.
\newblock \emph{Expert Systems}, 39(1): e12839.

\bibitem[{Poliak et~al.(2018)Poliak, Naradowsky, Haldar, Rudinger, and
  Van~Durme}]{poliak2018hypothesis}
Poliak, A.; Naradowsky, J.; Haldar, A.; Rudinger, R.; and Van~Durme, B. 2018.
\newblock Hypothesis only baselines in natural language inference.
\newblock In \emph{Proceedings of the seventh joint conference on lexical and
  computational semantics}, 180--191.

\bibitem[{Rianto, Yudistira, and Widodo(2025)}]{rianto2025engagement}
Rianto, M. A.~P.; Yudistira, N.; and Widodo, A.~W. 2025.
\newblock Engagement Facial Expression Classification Using Landmark-Based
  Geometric with Bimodal 2-Stream Graph Based CNN in Online Learning.
\newblock \emph{JOIV: International Journal on Informatics Visualization},
  9(3): 929--935.

\bibitem[{Saito and Rehmsmeier(2015)}]{saito2015precision}
Saito, T.; and Rehmsmeier, M. 2015.
\newblock The precision-recall plot is more informative than the ROC plot when
  evaluating binary classifiers on imbalanced datasets.
\newblock \emph{PloS one}, 10(3): e0118432.

\bibitem[{Schooler et~al.(2011)Schooler, Smallwood, Christoff, Handy, Reichle,
  and Sayette}]{schooler2011meta}
Schooler, J.~W.; Smallwood, J.; Christoff, K.; Handy, T.~C.; Reichle, E.~D.;
  and Sayette, M.~A. 2011.
\newblock Meta-awareness, perceptual decoupling and the wandering mind.
\newblock \emph{Trends in cognitive sciences}, 15(7): 319--326.

\bibitem[{Singh et~al.(2023)Singh, Hoque, Zeng, Wang, Ikeda, and
  Dhall}]{singh2023have}
Singh, M.; Hoque, X.; Zeng, D.; Wang, Y.; Ikeda, K.; and Dhall, A. 2023.
\newblock Do I Have Your Attention: A Large Scale Engagement Prediction Dataset
  and Baselines.
\newblock In \emph{Proceedings of the 25th International Conference on
  Multimodal Interaction}, 174--182. Paris, France: Association for Computing
  Machinery.

\bibitem[{Smallwood and Schooler(2006)}]{smallwood2006restless}
Smallwood, J.; and Schooler, J.~W. 2006.
\newblock The restless mind.
\newblock \emph{Psychological Bulletin}, 132(6): 946--958.

\bibitem[{Szep et~al.(2026)Szep, Rueckert, von Eisenhart-Rothe, and
  Hinterwimmer}]{szep2026finetuning}
Szep, M.; Rueckert, D.; von Eisenhart-Rothe, R.; and Hinterwimmer, F. 2026.
\newblock Fine-tuning Large Language Models with Limited Data: A Survey and
  Practical Guide.
\newblock \emph{Transactions of the Association for Computational Linguistics},
  14: 341--377.

\bibitem[{Tang et~al.(2024)Tang, Bi, Xu, Song, Liang, Wang, Zhang, An, Lin,
  Zhu, Vosoughi, Huang, Zhang, Liu, Feng, Zheng, Zhang, Luo, Luo, and
  Xu}]{Tang2024VideoLLMSurvey}
Tang, Y.~Y.; Bi, J.; Xu, S.; Song, L.; Liang, S.; Wang, T.; Zhang, D.; An, J.;
  Lin, J.; Zhu, R.; Vosoughi, A.; Huang, C.; Zhang, Z.; Liu, P.; Feng, M.;
  Zheng, F.; Zhang, J.; Luo, P.; Luo, J.; and Xu, C. 2024.
\newblock Video Understanding with Large Language Models: A Survey.
\newblock ArXiv preprint arXiv:2312.17432, arXiv:2312.17432.

\bibitem[{Tian(2026)}]{tian2026vision}
Tian, J. 2026.
\newblock Vision-Language Models in Teaching and Learning: A Systematic
  Literature Review.
\newblock \emph{Education Sciences}, 16(1).

\bibitem[{Toisoul et~al.(2021)Toisoul, Kossaifi, Bulat, Tzimiropoulos, and
  Pantic}]{toisoul2021estimation}
Toisoul, A.; Kossaifi, J.; Bulat, A.; Tzimiropoulos, G.; and Pantic, M. 2021.
\newblock Estimation of continuous valence and arousal levels from faces in
  naturalistic conditions.
\newblock \emph{Nature Machine Intelligence}, 3: 42--50.

\bibitem[{Vedernikov et~al.(2025)Vedernikov, Kumar, Chen, Sepp{\"a}nen, and
  Li}]{vedernikov2025vision}
Vedernikov, A.; Kumar, P.; Chen, H.; Sepp{\"a}nen, T.; and Li, X. 2025.
\newblock Vision Large Language Models Are Good Noise Handlers in Engagement
  Analysis.
\newblock \emph{arXiv preprint arXiv:2511.14749}.

\bibitem[{{WanTeam} et~al.(2025){WanTeam}, Wang, Ai, Wen, Mao, Xie
  et~al.}]{Wan2025}
{WanTeam}; Wang, A.; Ai, B.; Wen, B.; Mao, C.; Xie, C.-W.; et~al. 2025.
\newblock Wan: Open and Advanced Large-Scale Video Generative Models.
\newblock ArXiv preprint arXiv:2503.20314.

\bibitem[{Wen et~al.(2020)Wen, Sun, Yang, Song, Gao, Wang, and
  Xu}]{Wen2020Time}
Wen, Q.; Sun, L.; Yang, F.; Song, X.; Gao, J.; Wang, X.; and Xu, H. 2020.
\newblock Time-Series Data Augmentation for Deep Learning: A Survey.
\newblock \emph{arXiv preprint arXiv:2002.12478}.

\end{thebibliography}

\end{document}